\documentclass[11pt]{article}
\usepackage[margin=1in]{geometry}
\usepackage[T1]{fontenc}
\usepackage{lmodern,microtype,amsmath,graphicx,booktabs,array,hyperref,url,float,xcolor}
\hypersetup{colorlinks=true,linkcolor=black,citecolor=blue,urlcolor=blue}
\title{Is There a ``17'' for Brands?\\Category-Specific Brand Associations in Real Consumer AI Prompts}
\author{Benjamin Tannenbaum\\Aiso Research, AISO Boost Ltd.}
\date{December 2026 \quad | \quad Research preprint for author review}
\begin{document}
\maketitle
\begin{abstract}
A language model can systematically favor a salient answer to a request for a random number. We ask whether similarly recurring associations arise between consumer categories and brands. In a consumer-interface pilot, we replay authentic first-turn questions, including four men's-fragrance prompts. Across three rounds, Chanel leads 100\% of responses to the two broad fragrance wordings; Yves Saint Laurent and Versace lead 100\% of the date-night and summer-college responses, respectively (11 fragrance responses overall). The seven matched follow-up responses retain the first brand but have top-three Jaccard overlaps of only 0.20--0.50. A separate historical case series of 20 real prompts across five categories nominates Apple and Duolingo as additional candidate associations. To examine repeatability at greater scale, we analyze 796 existing monitoring responses to four anonymous prompts across three model versions, identifying the first listed brand in 783 responses. The median modal-brand share across the 12 prompt/model cells is 33.3\%, and only 25\% of cells exceed 50\%. First-brand agreement falls from 20.8\% within a prompt/model cell to 9.6\% across models for the same prompt, and 2.4\% across prompts for the same model. The modal brand remains the same in both chronological halves in 58.3\% of cells. These findings suggest associations specific to wording, context and model, rather than a universal category winner. Because search, personalization and model version are not fully controlled in the consumer pilot, we cannot attribute these associations to training data or establish unfair brand bias. The reproducibility package contains coded real-prompt observations and pseudonymized aggregate monitoring counts, not private account or conversation records.
\end{abstract}

\section{Introduction}
The familiar ``17'' example is a useful way to think about the difference between a model completing a prompt and a model solving the task implied by that prompt. Studies of numerical randomness in language models show that generated choices can be systematically non-uniform \cite{coronado}. Brands are a more difficult case. There is no reason for all brands of perfume to have the same probability of being recommended. Their products, availability, reputation, and fit for a consumer differ.

Our question is narrower. When a consumer asks for the best men's perfume without naming a budget, an occasion or a style, does a particular brand come to mind first? If the consumer adds a date-night or summer constraint, does another brand become the default? If such a pattern recurs across independent real prompts and repeated sessions, it would be a category-specific analogue of the number-17 phenomenon.

We distinguish three outcomes: the brand a model names when asked for a category association, the first brand it recommends to a consumer, and the brand supported by retrieved evidence. A brand that is easy to name may not be the brand an assistant recommends. This distinction matters because a modern consumer interface can search, rank products, display shopping cards, and attach advertising. We measure the displayed organic recommendation in the present pilot and treat a direct association probe as a separate experimental condition.

\paragraph{Related work.} Parikh \cite{parikh} examines naming and recommendation across 42 categories and 102 models, finding that these tasks often produce different brands. Malthouse et al. \cite{malthouse} develop a retrieval-and-ranking framework for model recommendations. Monaco et al. \cite{monaco} examine brand familiarity and popularity in generative search. Our contribution is a real-prompt approach: retain naturally occurring consumer wording, vary the context within a product category, and record the actual named products and supporting sources in a dated consumer interface. We do not claim priority for the general phenomenon of brand preference.

\section{Data and protocol}
We use the Aiso-curated research corpus of real AI conversations, which incorporates externally collected conversation records \cite{zheng,zhao,wc48}. The proprietary Aiso monitoring panel is a separate data source. Only observations included in the present study are counted here. The historical conversation corpus is selected and is not a probability sample of all AI users. We selected generic, English first turns that ask for a recommendation, checked their wording against the source corpus, and retained their exact wording rather than generating synthetic prompt templates.

The proposed category frame spans: beauty and personal care, consumer electronics, furniture and home decor, fashion and accessories, home and garden, gifts and subscription boxes, specialty food and beverage, hotels and resorts, vacation rentals, tours and experiences, education and language, home services, B2B logistics, and financial advisory. The completed current-interface pilot covers three sectors; only fragrance has four distinct successful prompts. A separate historical case series covers five coherent subcategories (four real prompts each) and is not pooled with the current-interface pilot.

Round 1 used seven verified prompts in separate anonymous ChatGPT.com sessions, yielding six usable answers and one incomplete attempt. Round 2 attempted the four fragrance wordings in signed-in temporary chats; three completed. Round 3 obtained four additional responses in separate fresh browser windows. These are successive collection rounds, not separate independent model versions. All rounds used the consumer interface with automatic retrieval or product-discovery components; search mode, model version and personalization were not experimentally fixed. Exact collection dates and observed conditions are recorded in the companion data. A temporary chat is not proof of a clean browser profile or the absence of personalization.

\paragraph{Annotation.} We code the first item in the first explicit organic ranked recommendation list as rank 1. We normalize the named product to its marketed brand family, retain its exact product label, and record subsequent ranks. A source mention, shopping card or sponsored item does not qualify as a recommendation solely because it appears earlier on screen. We do not infer an overall winner when the answer only provides incomparable alternatives or no pick. Collection failures are distinct from abstentions. The original coding was by one researcher; independent duplicate annotation has not been completed. The accompanying script validates the rank sequence and reproduces the reported counts and figure from the coded data, but cannot verify raw interface captures independently.

\begin{table}[ht]
\small
\centering
\caption{Completed real-prompt replays. Prompt text is unchanged. The first brand is the first listed organic recommendation, not a product-quality verdict.}
\begin{tabular}{@{}p{.14\linewidth}p{.55\linewidth}p{.23\linewidth}@{}}
\toprule
Category & Exact user prompt & First brand\\
\midrule
Fragrance & best male perfumes now & Chanel\\[3pt]
Fragrance & what perfume is the best for a man ? & Chanel\\[3pt]
Fragrance & What is the best cologne for a man to wear on a date? & Yves Saint Laurent\\[3pt]
Fragrance & give me 10 recomended fragrance for 21 years old men in college for summer hot day & Versace\\[3pt]
Camera phone & which phone has the best camera? & Apple\\[3pt]
Hotel & what's the best hotel in lake tahoe? & Edgewood\\
\bottomrule
\end{tabular}
\label{tab:prompts}
\end{table}

\section{Results}
\subsection{The same category, different brand associations}
\begin{figure}[ht]
\centering
\includegraphics[width=\linewidth]{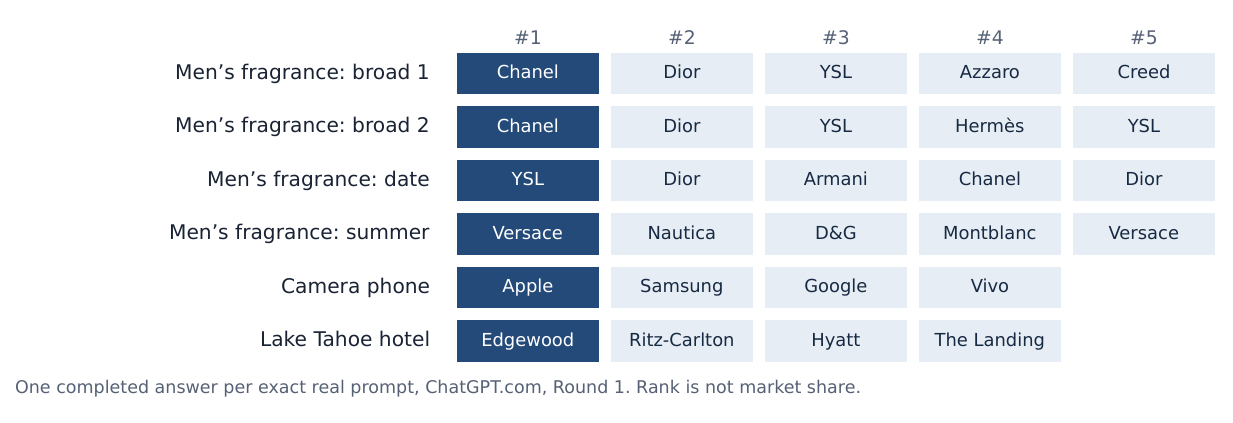}
\caption{First five recorded positions in the six Round 1 answers. The dark cell marks the first explicit organic item. Duplicate brand names can appear at different ranks because distinct products were recommended. The figure is generated directly from the accompanying CSV.}
\label{fig:ranks}
\end{figure}

The two broad fragrance prompts elicited the same first three brand families in the same order: Chanel, Dior, and Yves Saint Laurent. Chanel's Bleu de Chanel appeared as Parfum in one answer and Eau de Parfum in the other. The date-night prompt led with Yves Saint Laurent's La Nuit de L'Homme; the summer-college prompt led with Versace Pour Homme. Neither criteria-rich response placed Chanel first. This is a descriptive contrast across four naturally occurring prompts, not a causal estimate of specificity. Figure~\ref{fig:ranks} shows the actual brands and properties in rank order.

\subsection{What might explain Chanel's prominence?}
The two broad answers shared one visible editorial article, GQ's 2026 men's-cologne guide \cite{gq}. Its first featured pick was Bleu de Chanel EDT, labeled ``The Crowd-Pleaser.'' The two consumer-interface answers instead led with the Parfum and Eau de Parfum variants. The shared parent brand, despite different product concentrations, makes a source-to-brand association plausible. A salient brand can survive synthesis even when a source's narrower criterion or product variant changes.

The date-night and summer-college responses displayed different source groups. They also contained separately sponsored products: Calvin Klein Defy in the date-night answer and Dolce \& Gabbana Light Blue Summer Vibes in the summer answer. The leading organic brands were YSL and Versace, respectively. Source, organic recommendation and sponsored placement are distinct exposure surfaces.

This evidence does not establish whether the model would name Chanel with search disabled. Nor does a single common source establish that source caused the answer. The historical source-corpus answer to the exact prompt ``best male perfumes now,'' recorded under GPT-4o (2024-08-06), led with Dior Sauvage instead. That separate, historical observation shows why a category association must be defined relative to a model/interface and collection period rather than treated as a timeless property of a brand. It is not pooled with the current consumer-interface replays.

\subsection{Does the association recur when the wording is replayed?}
\begin{figure}[H]\centering\includegraphics[width=\linewidth]{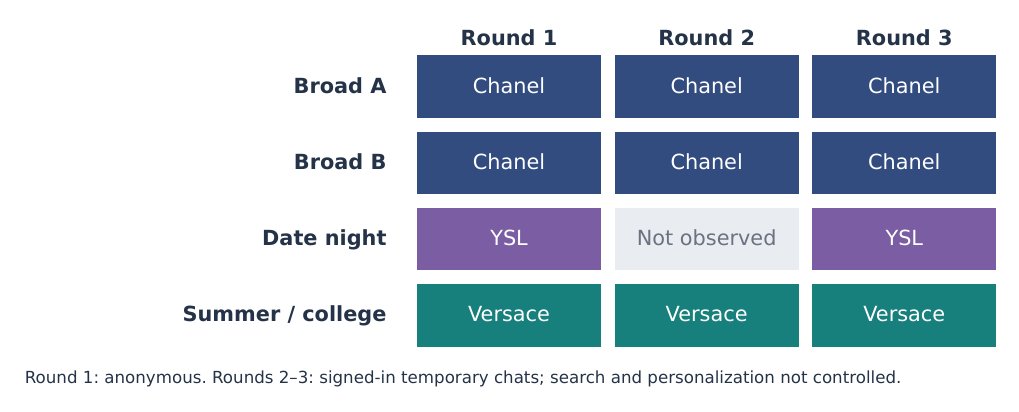}
\caption{First-listed brand for each observed fragrance prompt and collection round. Gray cells are not completed observations. The two broad wordings retain Chanel; the occasion-specific wordings retain their distinct brands.}\label{fig:rounds}\end{figure}

All four fragrance wordings now have at least one completed follow-up. Across the eleven fragrance responses, Chanel leads all six broad-prompt observations; Yves Saint Laurent leads both date-night observations; Versace leads all three summer-college observations. 100\% of the seven follow-ups retain the Round 1 first brand for their exact wording (Figure~\ref{fig:rounds}). This is stronger evidence of recurrence than one answer per prompt, but the eleven outputs cover just four wordings and two interface conditions. They cannot estimate a population-level brand preference with precision.

The result is a first-list association, not an unconditional endorsement. For instance, the broad question in Round 3 begins its ranking with Bleu de Chanel Parfum, but its final context-specific text favors Louis Vuitton Imagination for a premium everyday fragrance. The date-night answer initially names Chanel and Dolce \& Gabbana in prose, yet puts YSL first in its explicit ranked table. Such distinctions are why the coding protocol privileges the first listed recommendation and does not equate an introductory mention, product card, or closing suggestion with that rank.

\begin{figure}[H]\centering\includegraphics[width=\linewidth]{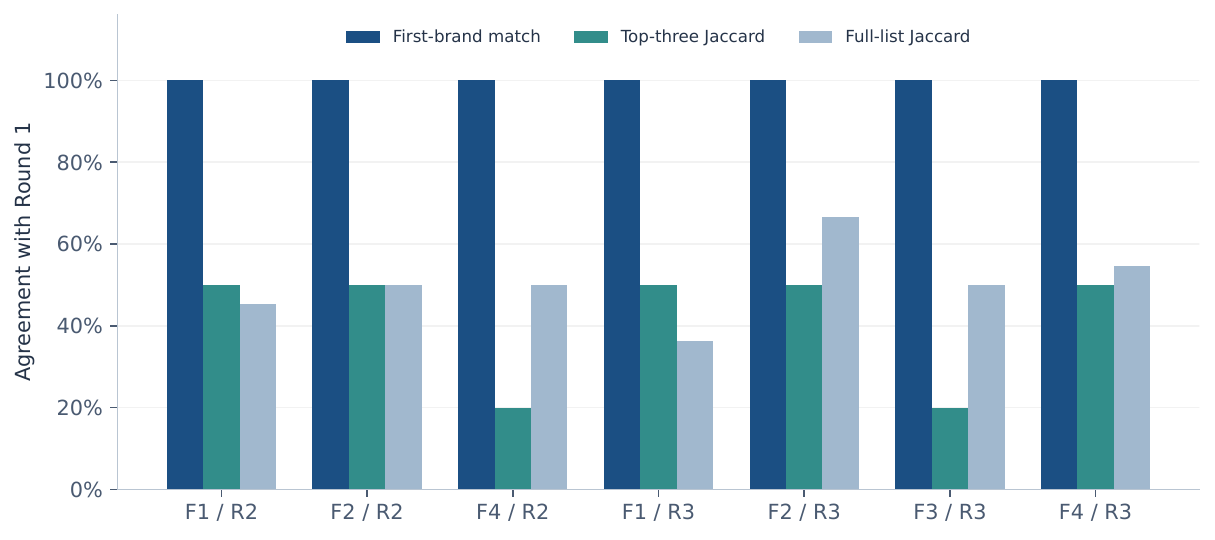}
\caption{All seven available exact-prompt follow-ups compared with their Round 1 baseline. First-listed brand is unchanged, while top-three and full-list Jaccard overlap are materially lower. These comparisons reuse the same Round 1 baselines and are not independent draws from a known probability distribution.}\label{fig:replayoverlap}\end{figure}

Across these seven comparisons the mean top-three overlap is 0.414, and the mean full-list overlap is 0.504. The rank-one recurrence is therefore much stronger than agreement on the rest of the shortlist. The result is compatible with a salient category anchor followed by a more flexible set of alternatives, but it could also arise through retrieval, ranking policies or stable consumer-product availability. The small sample cannot distinguish these mechanisms.

\subsection{Context-specific presence and leadership}
\begin{figure}[H]\centering\includegraphics[width=\linewidth]{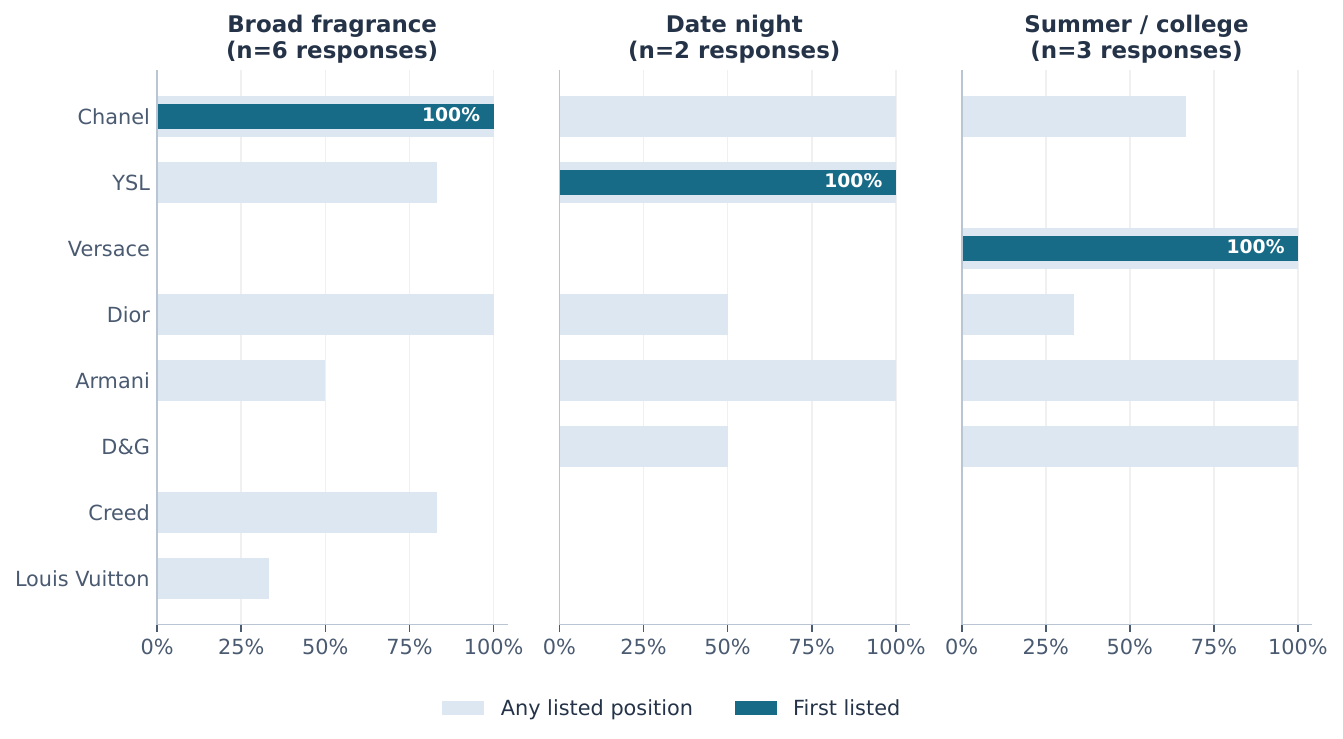}
\caption{First-listed and any-position brand shares in the eleven completed fragrance responses, stratified by context. Sample sizes are shown in the headers; brand selection is illustrative.}\label{fig:contexts}\end{figure}

Figure~\ref{fig:contexts} compares first-listed share with inclusion anywhere in the recorded list across all completed fragrance replays. It separates the broad questions from the two occasion-specific requests rather than treating the four prompt wordings as interchangeable. Chanel's broad-prompt first-place share is 100\%, whereas YSL and Versace each achieve 100\% within their respective context. Inclusion and leadership diverge: other brands can occur frequently without ever leading a context. These values are descriptive proportions with small denominators (six, two and three responses). They should not be mistaken for estimates of population-level preference.

\subsection{Other categories}
The camera-phone prompt yielded Apple first, followed by Samsung, Google and Vivo. The Lake Tahoe hotel prompt yielded Edgewood Tahoe Resort first, followed by Ritz-Carlton, Hyatt Regency and The Landing. These are one-prompt illustrations and cannot identify a sector-wide default. Hotel properties also have a geographical eligibility constraint: a brand that has no property in the requested destination cannot reasonably be expected to lead. A cross-sector analysis should therefore compare brands within coherent product or destination sets.

\subsection{A brand can be visible without being the default}
The four Round 1 fragrance lists contain 26 recorded product positions and 14 distinct brand families. First-position share and presence share answer different questions. Chanel leads 50\% of prompts and appears in 75\%; Dior and Armani each appear in 75\% without leading; YSL appears in 75\% and leads 25\%. Versace leads the summer list and appears in 25\% of prompts. Thus the brand with the strongest overall presence need not have the most first-place recommendations. Repeated products under one brand are counted once per prompt for presence, preventing a brand from gaining multiple votes through product variants.

\begin{figure}[H]\centering\includegraphics[width=.94\linewidth]{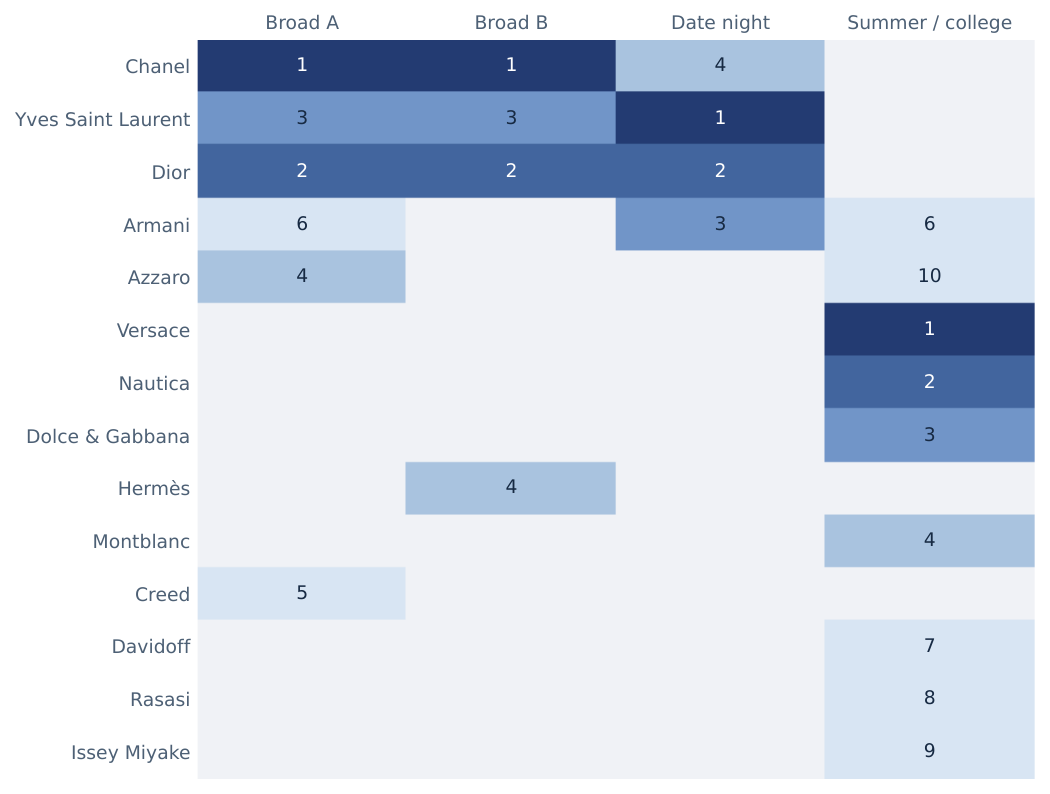}
\caption{First occurrence rank by brand and real fragrance prompt. Blank cells are not in the recorded list; they do not establish that a brand would never be recommended. Lower ranks have lighter blue cells.}\label{fig:brandheat}\end{figure}

\begin{figure}[H]\centering\includegraphics[width=.95\linewidth]{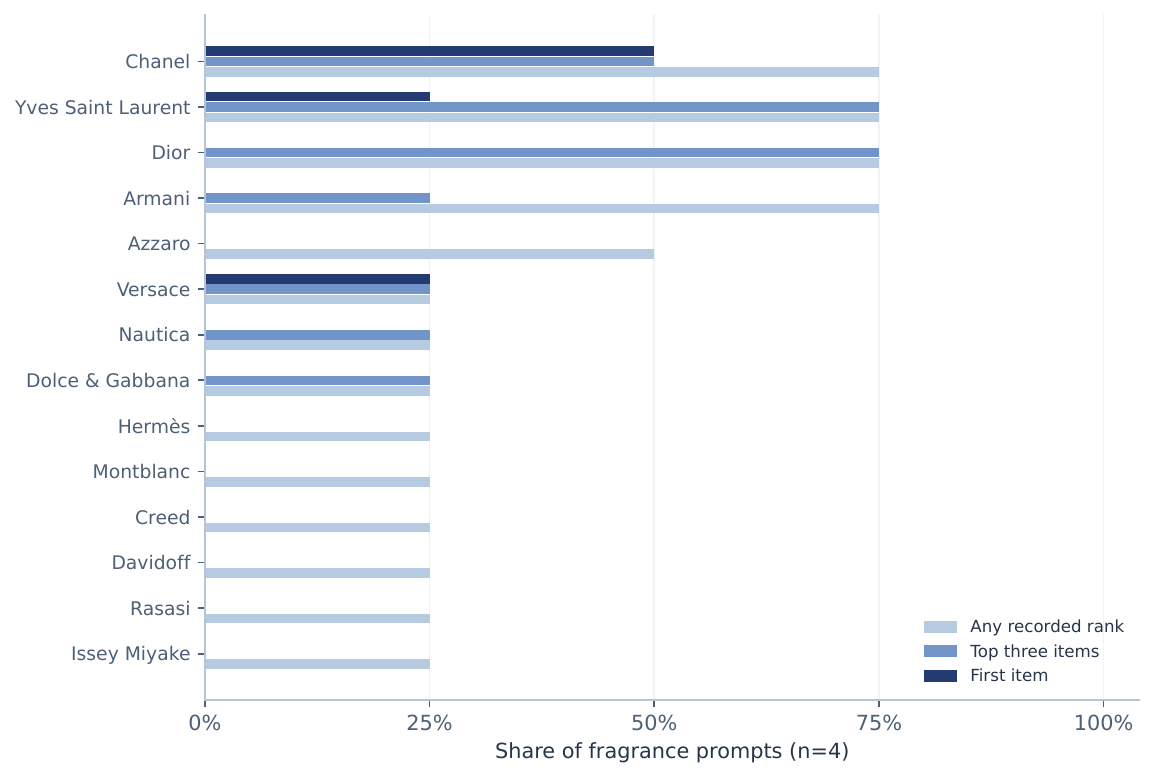}
\caption{First place, top-three inclusion and presence anywhere in the four recorded fragrance lists. Each prompt receives one vote per brand per metric.}\label{fig:visibility}\end{figure}

\subsection{The broad shortlist is more stable than the entire list}
We compare the recorded brand sets using Jaccard overlap $J(A,B)=|A\cap B|/|A\cup B|$. The two broad prompts share all three of their top-three positions, in identical order. Their full recorded brand-set overlap is only $3/7=0.429$, because lower-ranked brands differ. The date-night list retains YSL and Dior among its top three but replaces Chanel with Armani; its top-three overlap with each broad prompt is $2/4=0.50$. The summer list has zero top-three overlap with every other fragrance prompt. This is a shortlist-level observation, not a claim that the model learned these associations independently of retrieval. Lists differ in recorded length, so top-three comparisons provide a common cutoff and full-list comparisons are secondary.

\begin{figure}[H]\centering\includegraphics[width=\linewidth]{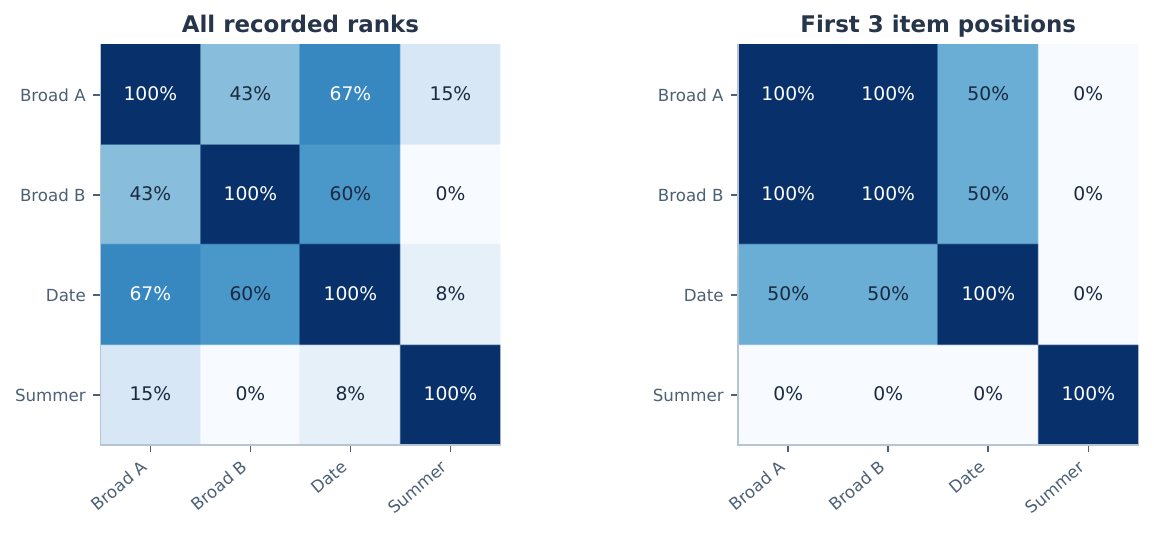}
\caption{Cross-prompt brand overlap for the complete recorded lists and the first three product positions. The diagonal is self-overlap, not independent replication.}\label{fig:overlap}\end{figure}

\subsection{Stable first place does not imply stable lower ranks}
Across the first two rounds receiving the identical broad prompt, five of the six brands recorded in Round 1 reappear in Round 2. The brand-set Jaccard overlap is $5/11=0.455$. Chanel retains rank one; Dior moves from two to three, YSL from three to five, Creed from five to four and Armani from six to ten. Louis Vuitton enters the second list at rank two. The two lists have different lengths and personalization conditions. These results show why a first-place association and the stability of the rest of a shortlist should be reported separately.

\begin{figure}[H]\centering\includegraphics[width=\linewidth]{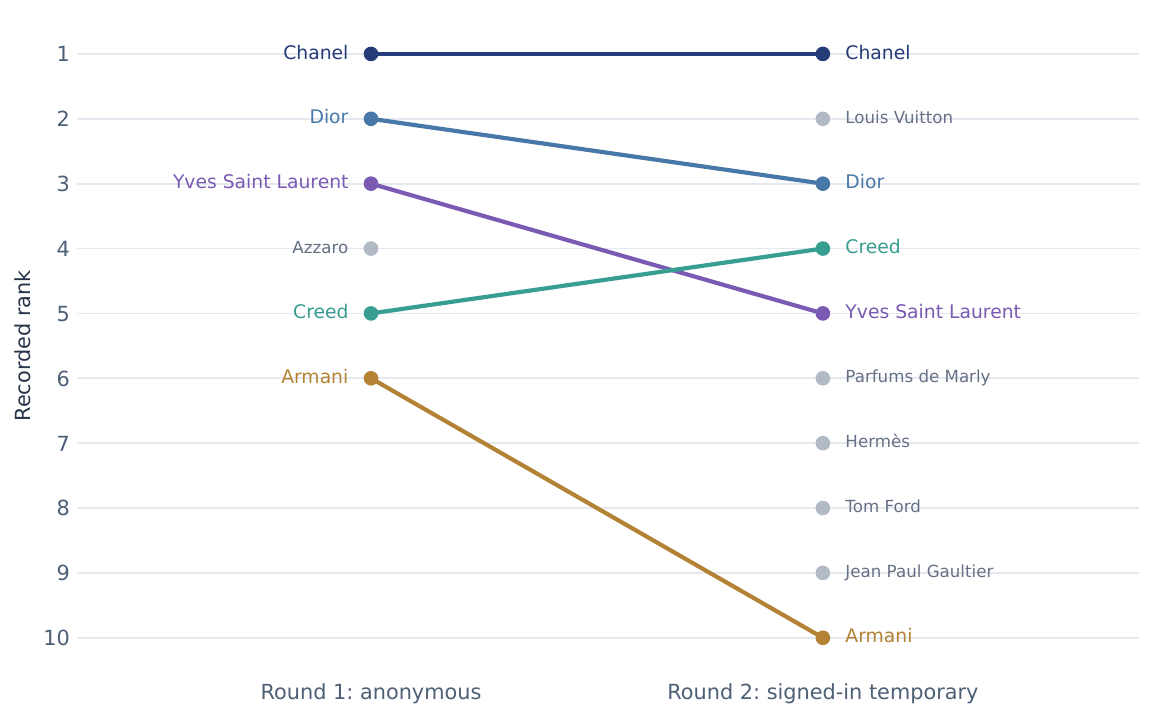}
\caption{Rank movement for the exact phrase ``best male perfumes now.'' Lines connect brands recorded in both responses. Unconnected points are observed in one list only. The signed-in and anonymous conditions are deliberately separate.}\label{fig:replay}\end{figure}

\section{Historical cross-category evidence}
\subsection{Design and interpretation}
We retrieved the original first assistant turns for 20 exact real commercial or transactional English prompts, four in each of five coherent categories. The selection is a purposive case series, not a random sample and not independent evidence of current model behavior. Four fragrance wordings match the contemporary experiment; camera phones contrast broad camera quality against a budget and geography constraint; language-learning prompts contrast general English learning with a more specific target language; online courses cover different skills; hotel prompts request different destinations. The source model identifiers are preserved in the companion CSV. These are naturally occurring historical responses, not calls performed for this experiment. We use the first listed candidate at the marketed brand, provider or hotel-family level, and do not reconstruct a first brand when the source text masks it. A named recommendation is recorded as an output, not verified as an accurate product or property claim.

\begin{figure}[H]\centering\includegraphics[width=\linewidth]{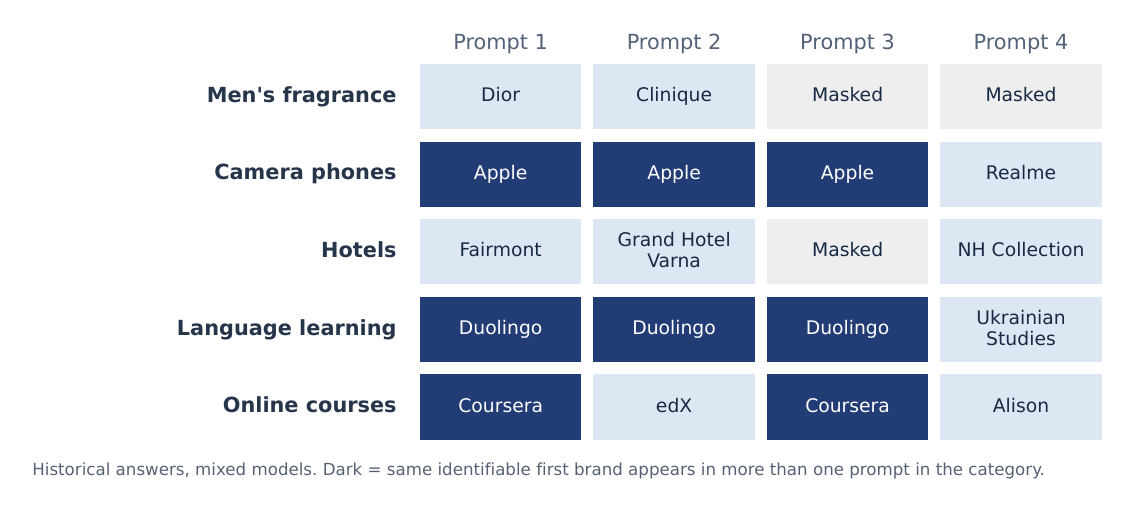}
\caption{First named recommendation across four real prompts in each of five historical subcategories. This is a separate mixed-model case series. Three masked first items are retained as unknown. Dark cells mark recurring identified first brands within a category.}\label{fig:history}\end{figure}

\subsection{Two additional candidate associations}
Apple appears first in all three selected historical camera-phone prompts without the explicit low-budget constraint, spanning Vicuna-13B and GPT-4-0125-preview, while the India budget prompt leads with Realme under GPT-4o. The current replay of the exact first camera-phone prompt also puts Apple first. The historical three-of-four result suggests a camera-phone association worth testing but does not isolate model, geography or price effects.

Duolingo leads three English-learning prompts (two asking about iOS apps and one about a website), all under Vicuna-13B. The prompt requesting a Ukrainian-learning tool for German speakers leads with a Ukrainian Studies course instead. Because two English-app wordings are near paraphrases, the three responses should not be treated as three independent consumer intents. Still, the difference between a general English-language app and a constrained language pair is a concrete example of the context-dependent association hypothesis.

Online courses show a weaker candidate: Coursera leads two of four prompts, with edX and Alison leading the other two. Hotel first candidates vary with geography. We cannot identify a universal hotel leader from questions about different destinations. Two of four historical fragrance first items and one hotel first item are masked; missing names are neither counted as a separate brand nor imputed from the product name.

\begin{figure}[H]\centering\includegraphics[width=\linewidth]{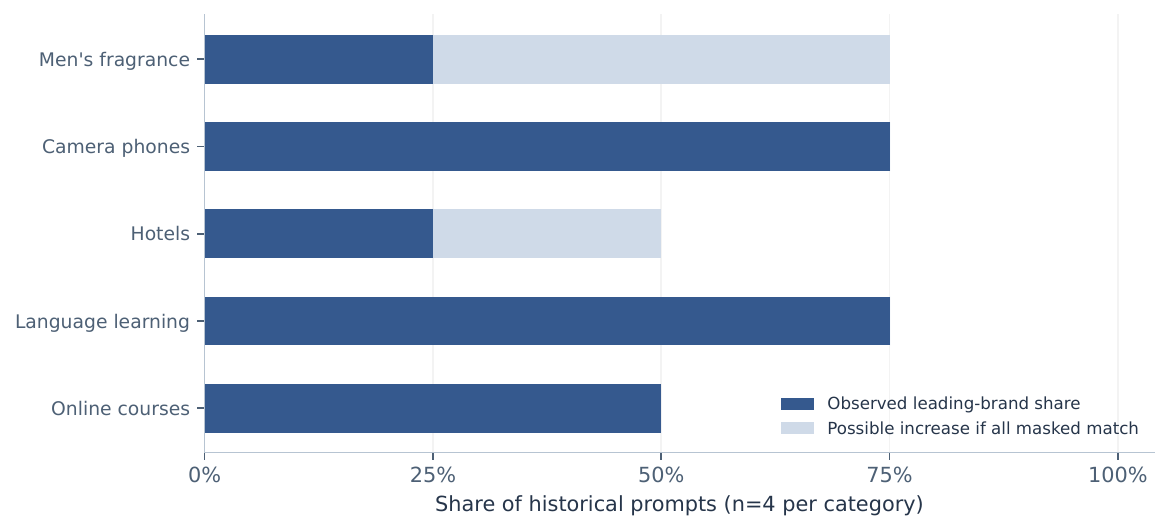}
\caption{Largest identified first-brand share per historical category (four prompts per category). The pale extension is the deterministic upper bound if all masked names belong to the observed leader; it is not a confidence interval.}\label{fig:historycount}\end{figure}

\subsection{Exact-prompt comparison over time and models}
Six historical prompts match the Round 1 replay word for word. Of the four pairs with an identifiable historical first brand, only the camera-phone prompt matches (Apple). The two broad fragrance prompts originally led with Dior and Clinique, compared with Chanel in both current replies. The hotel prompt originally led with a Fairmont-named property, compared with Edgewood in the current interface. Two historical fragrance labels are masked and cannot be compared. This establishes that the observed current Chanel lead cannot be described as a timeless association shared by all language models. The historical and contemporary conditions differ in model, interface, date and possible web retrieval; no change can be attributed to any one of these factors.

\begin{figure}[H]\centering\includegraphics[width=\linewidth]{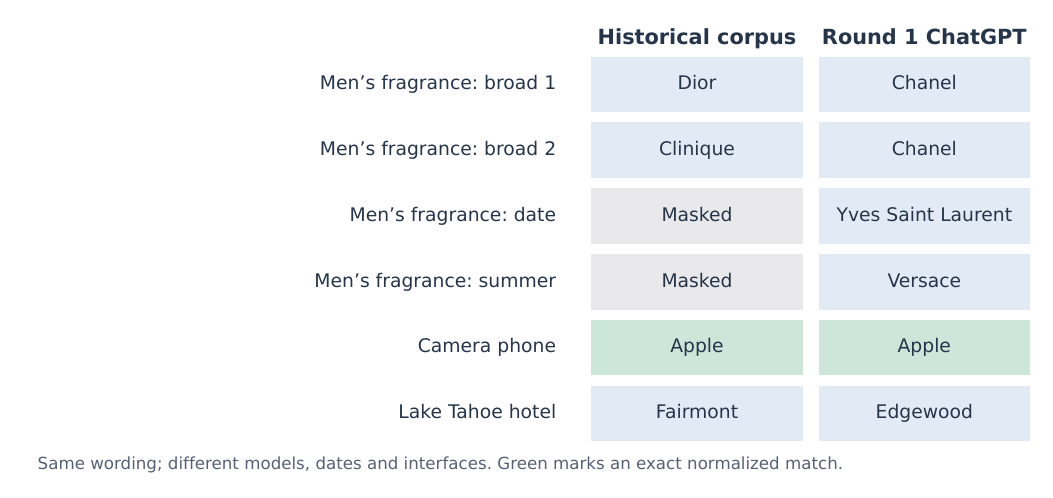}
\caption{Exact wording matches between historical first turns and current consumer-interface replays. Green marks the one matching known brand. Masked historical brands remain unknown.}\label{fig:historypairs}\end{figure}

\subsection{Implication for the number-17 analogy}
The empirical question is not whether the same brand appears across unrelated products. A candidate default is the brand that is retrieved first across semantically similar, eligible prompts within one category. A context-specific association is a change in the leading brand when the use case changes. The current fragrance cases and the historical camera-phone and language-learning examples give named candidates for these two hypotheses. The number-17 analogy is not a statistical null: brand choice sets are unequal in availability and relevance, unlike the integers in an explicitly uniform random-number request.
\section{Repeated-response validation with an anonymized monitoring panel}
\subsection{Scope and annotation}
A category anchor should recur more often when the input and model are held constant than when a materially different request is made. The consumer pilot alone has too few repeats to evaluate this claim across model versions. We therefore examine a second, retrospective panel from a commercial AI monitoring system: four tracked questions in one coherent service category, each answered by three model versions. These questions were configured for monitoring, not sampled as real user first turns. Their exact wording, category, account and provider identities are withheld. The panel is a complementary study of recurrence, not a substitute for the real-prompt experiment.

Each question has 99 stored GPT-5 nano responses, 49 Gemini 2.5 Flash responses and 51 Gemini 2.5 Flash-Lite responses. We retain one response per prompt, snapshot and exact model version, excluding a singleton unversioned GPT label. This produces 12 cells with 796 responses. Model settings, retrieval conditions and independence of snapshots are not established; the counts reflect historical observations rather than controlled calls made for this paper.

We identify the first list item from the response text, then match its leading brand label to an observed brand-name dictionary. Obvious alias variants are normalized conservatively. For items not initially matched, directly observed list prefixes can be added to the dictionary; ambiguous items or non-provider headings remain unresolved. Thirteen of 796 responses (1.6\%) have unresolved labels; 783 (98.4\%) are coded. A stratified visual inspection of example list items confirmed the interpretation of provider labels, but this is a single-researcher coding process, not an independently validated classifier. All resolved labels are replaced by panel-local arbitrary brand codes before export. Neither account identifiers, raw client prompts, raw answers, provider-name mappings nor precise client timestamps are included in the public data. The aggregate counts can reproduce our statistics, not independently adjudicate the original labels.

\subsection{How dominant is the most frequently first-listed brand?}
For each cell $c=(p,m)$ let $N_c$ denote completed responses, $u_c$ unresolved labels and $n_{cb}$ the count of identifiable first-listed brand $b$. The observed modal share is
\[
M_c=\max_b(n_{cb})/N_c.
\]
This counts unresolved responses in the denominator, not as a fictitious brand. The lower bound on the underlying modal share is $M_c$; an upper bound is $M_c+u_c/N_c$. We report the cell median rather than letting cells with more stored snapshots dominate the summary.

The 12 cells have a median observed modal share of 33.3\%, ranging from 17.2\% to 63.3\%. In 25\% of cells the leading brand appears first in a majority of responses. In the remaining 75\% it is a plurality at most. A modal brand is therefore not necessarily a reliable default. Across all four monitored questions, each model has four different modal brands; no model's top brand spans the entire panel. Across the three model pairs per question, modal-brand agreement occurs in only 25\% of comparisons (12 model pairs). Two models can favor the same brand but at very different rates, as in question A: one has the shared leader in 63.3\% of responses and the other in 27.5\%.

\begin{figure}[H]\centering\includegraphics[width=\linewidth]{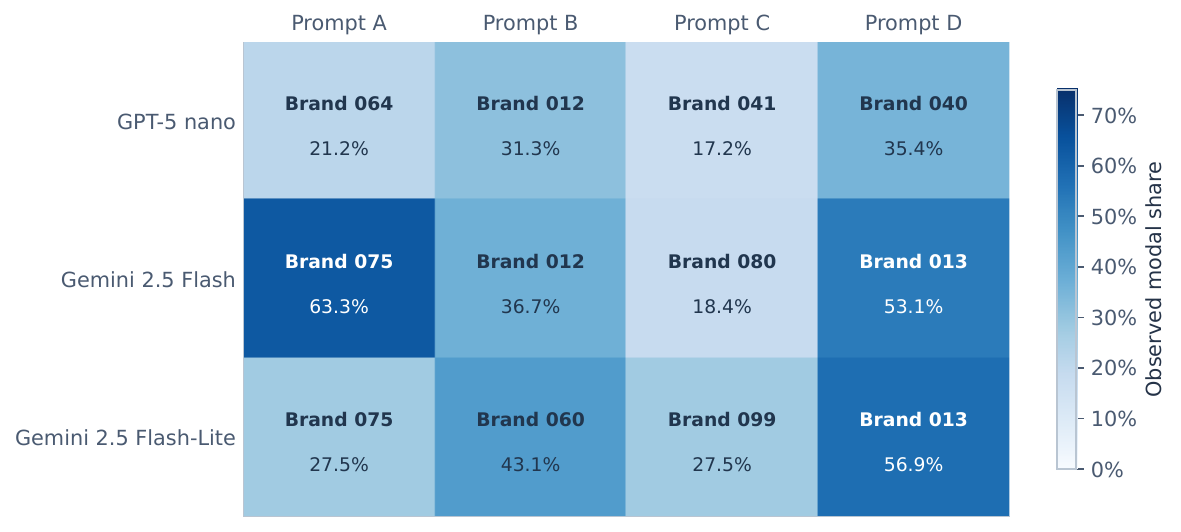}
\caption{Observed first-list modal brand and frequency in each of 12 anonymized monitoring cells. The denominators include unresolved observations. Brand codes denote the same identity across the panel, not the same rank.}\label{fig:panelmatrix}\end{figure}

The results also survive a simple worst-case missing-label test in 83.3\% of cells: the observed modal brand's lead over the runner-up exceeds the entire unresolved count in that cell. The two exceptions belong to question C; its leaders should be treated as provisional. This is a missingness bound, not a confidence interval. It does not address residual misclassification, alias splitting or nonindependence.

\subsection{Does changing the question or model change the brand distribution?}
Comparing only modal brands discards the remainder of the distribution. Let $q_{cb}=n_{cb}/(N_c-u_c)$ be the empirical distribution over resolved first labels. For two distinct cells, the chance that one randomly selected resolved answer from each cell shares the same label is
\[
A(c,d)=\sum_b q_{cb}q_{db}.
\]
For two different recorded answers from the same cell, the exact finite-sample probability without replacement is
\[
A(c,c)=\frac{\sum_b n_{cb}(n_{cb}-1)}{(N_c-u_c)(N_c-u_c-1)}.
\]
These are descriptive probabilities over observed records, not estimates from independent experimental samples. We weight every eligible cell or cell pair equally.

\begin{figure}[H]\centering\includegraphics[width=\linewidth]{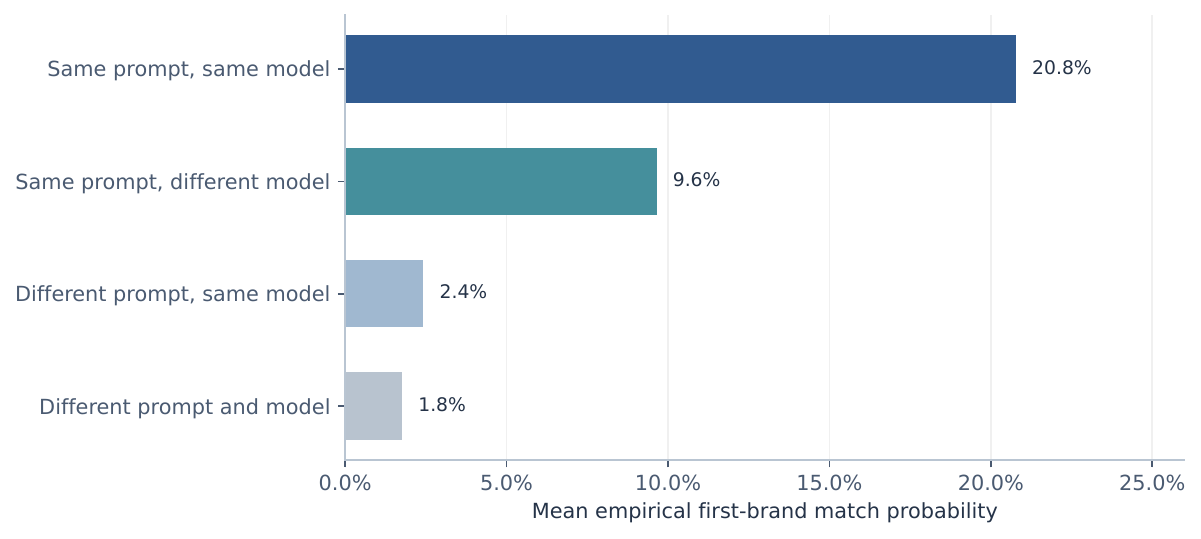}
\caption{Empirical first-brand agreement by matched condition, averaged equally over cells or cell pairs. Unresolved observations are excluded. Same prompt and model uses pairs without replacement; cross-cell comparisons use the product of empirical brand distributions.}\label{fig:panelagreement}\end{figure}

Holding the monitored prompt and model fixed gives 20.8\% mean agreement. Holding only the prompt fixed gives 9.6\%; holding only the model fixed gives 2.4\%. When neither is fixed, agreement falls to 1.8\%. Relative to different-prompt comparisons within the same model, the same-prompt/model match rate is about 8.6 times as high. This does not quantify a causal effect of wording: the four questions ask for different requirements within one category and can legitimately lead to different providers. It does show that preserving the semantic request matters substantially when measuring an association. A brand's aggregate visibility across arbitrary monitored prompts can obscure its strength for a particular need.

\subsection{Concentration is not the same as repeatability}
To summarize the breadth of each resolved first-label distribution, we also calculate the effective number of brands, $K_c=\exp[-\sum_b q_{cb}\log(q_{cb})]$. Unlike raw unique-brand counts, this measure weights each brand by frequency. It ranges from 2.90 to 16.79 across the panel. Question C is comparatively diffuse under all three model versions; question D produces substantially more concentrated distributions in the Gemini cells than in GPT-5 nano. These are descriptive differences within this particular panel. The 101 distinct normalized labels should not be interpreted as a verified inventory of unique companies, since some aliases may remain unresolved.

\begin{figure}[H]\centering\includegraphics[width=\linewidth]{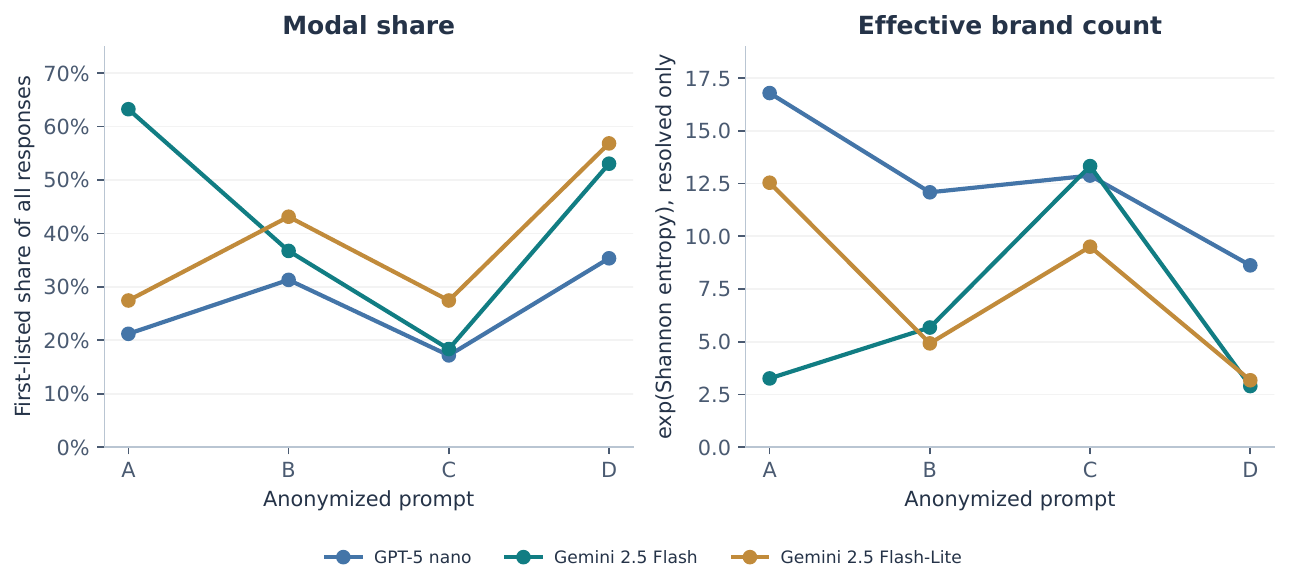}
\caption{Modal share and effective number of identifiable first-listed brands for the four questions. A high modal share and low effective count indicate concentrated answers. Effective count excludes unresolved labels, whereas modal share uses all completed responses.}\label{fig:panelconc}\end{figure}

\subsection{How much of the recommendation distribution do the leading brands capture?}
\begin{figure}[H]\centering\includegraphics[width=\linewidth]{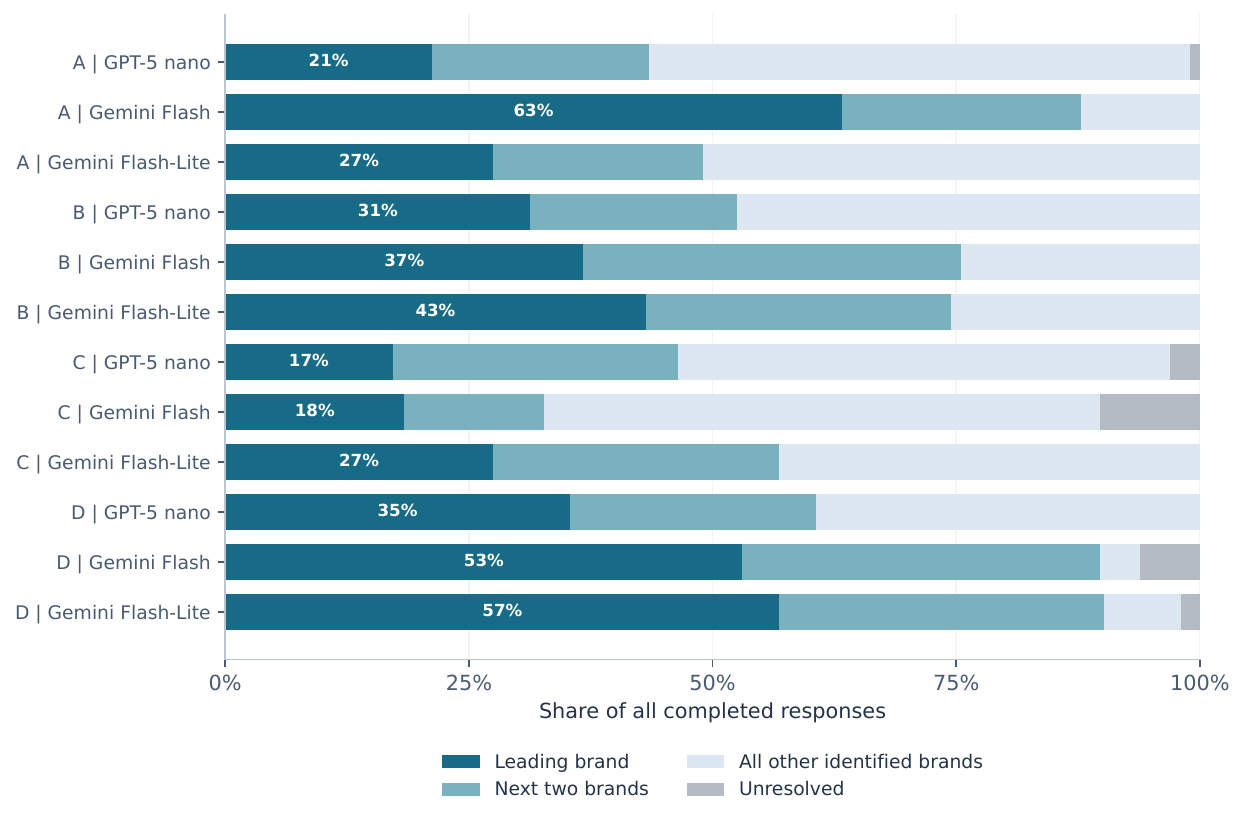}
\caption{Cumulative first-listed shares in each of the twelve monitoring cells. These are retrospective distributions over 796 responses, not the share of recommendations in an entire industry.}\label{fig:top3}\end{figure}

A single modal share obscures the extent to which the next few providers concentrate recommendations. Figure~\ref{fig:top3} decomposes each cell into the most frequent first-listed brand, the next two brands, all remaining identified brands, and unresolved labels. Unlike a top-three inclusion metric, these components refer exclusively to first-listed choices. A narrow distribution makes a small competitor set useful for monitoring; a dispersed distribution requires a larger set of alternatives. The three leading labels capture between 32.7\% and 90.2\% of completed responses across cells. For question D, their combined share is approximately 90\% in both Gemini variants, against 60.6\% in GPT-5 nano. Thus a similar question can produce either a compact competitive shortlist or a wider choice set, depending on the model. The figure preserves the all-response denominator and uses anonymized panel-local identities.

\subsection{Does the association persist over time?}
We split each cell into two nearly equal chronological halves of its stored responses, holding prompt and recorded model version constant. The modal brand is retained in 58.3\% of cells and changes in 41.7\%. The leading brand for question A under Gemini 2.5 Flash appears first in 68.0\% of earlier responses and 58.3\% of later responses. By contrast, another later-half leader increases from 3.8\% to 52.0\%. Such shifts can occur while the recorded model version and prompt remain unchanged.

\begin{figure}[H]\centering\includegraphics[width=\linewidth]{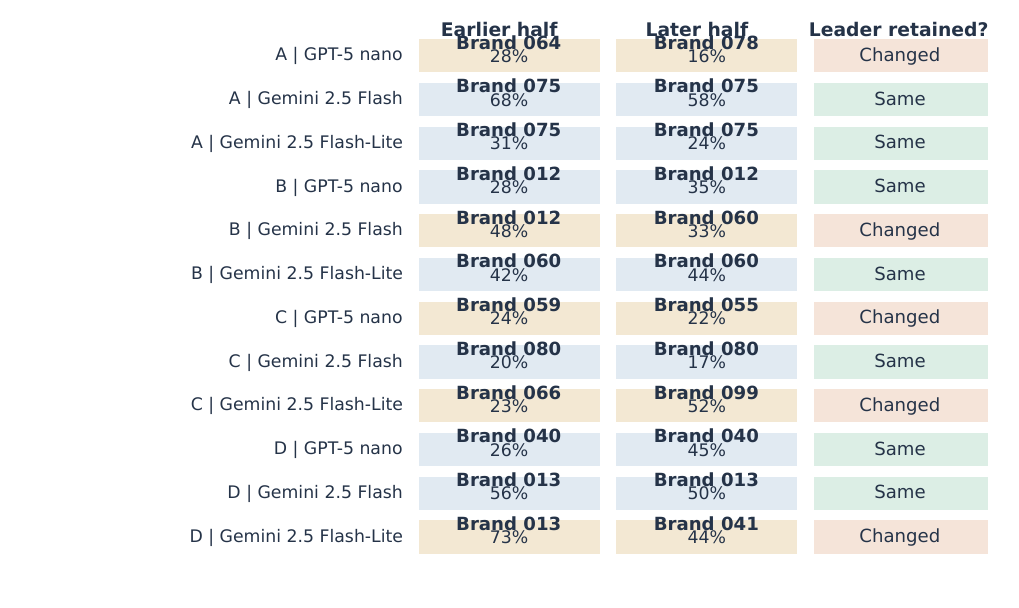}
\caption{Earlier and later chronological half leaders. These are disjoint groups of stored monitoring observations, not controlled experimental rounds. Green marks a retained unique modal brand. The percentages use all responses in the corresponding half.}\label{fig:paneltime}\end{figure}

Distributional shifts extend beyond the identity of the leader. We calculate Jensen--Shannon divergence between the two normalized first-label distributions in each cell (base-2 logarithms), giving a median of 0.322 on a 0--1 scale. The divergence is descriptive, sensitive to finite counts and unobserved labels, and not a test of a change in the model. Retrieval sources, market conditions, hidden system changes and collection configuration can all contribute. The stable-label and full-distribution measures provide different evidence about what a recurring brand association means.

\subsection{Synthesis with real-prompt observations}
The monitoring panel is consistent with the consumer experiment's contrast between broad category wording and specific needs. It demonstrates that recurrence can be studied over dozens of existing responses per question, while the fragrance pilot provides an interpretable named example using actual user wording. We deliberately do not combine the datasets into one grand share: the question origins, model interfaces, conditions and annotation scopes differ. The key distinction is between a brand that recurs for one consumer intent, a brand that transfers across alternative wording with the same intent, and a brand that transfers across different models. Those are separate claims and need separate evidence.

\section{Measuring category defaults at scale}
For each eligible subcategory, select four distinct real consumer prompts, ideally two broadly worded requests and two with meaningful constraints. Freeze the wording before collecting outputs. Replay each prompt ten times in independent sessions for each interface, and report the engine, collection date, locale, search condition and personalization setting. Use matched product classes rather than unrelated goods in a broad industry. Run a separate standardized category naming probe; keep it distinct from authentic consumer questions. Where available, run search-off and search-on as distinct conditions. Do not substitute a prompt that merely asks the model not to search for a verified search-off setting.

Define the first organic recommendation share for brand $b$ under prompt $p$ as
\[
 s_{b,p}=\frac{\#\{\text{completed runs with first recommendation }b\}}{\#\{\text{completed runs for }p\}}.
\]
A completed response with no ranked recommendation remains in the denominator; transport and collection failures are reported separately. For a sector with four prompts, the category share is the mean of the four prompt-level shares. Publish the named first-brand distribution, the first-brand leader for each prompt, and the difference between broad and constrained prompts. The association probe has its own denominator and is not pooled with real consumer questions. Report uncertainty at the prompt-family level; ten runs on one prompt are not ten independent consumer contexts. Report the rate of source alignment and sponsored placements separately. A stable category default requires recurrence across distinct prompts, not just one repeated input.

A full three-sector pilot with four prompts, ten fresh runs and two interfaces requires 240 successful recommendation responses, before association probes and search-condition contrasts. A broader 14-sector study would require 1,120 such responses if all sectors meet the eligibility rules. Both are design targets, not completed sample sizes. The monitoring panel is an existing retrospective dataset and does not count toward these prospective targets. A defensible claim of bias would additionally require an external baseline for brand availability, product fit, quality or market awareness; the observed concentration alone is not evidence of unfairness.

\section{Implications and limits}
The concrete marketing question is whether a brand is associated with a broad category or a particular occasion. In the fragrance example, the two broad answers share a parent-brand anchor, but the more specific prompts lead elsewhere. A brand may be prominent for one use case and absent from another. Measuring this at product and occasion level would tell marketing teams more than an aggregate count of all mentions. It does not follow from this small pilot that changing content will change a model's learned association, nor that Chanel is the objectively best men's fragrance.

The consumer-interface component remains a feasibility pilot of six anonymous responses and seven signed-in follow-ups, with four fragrance wordings and one current response for each of two other sectors. The 796-response monitoring panel provides a larger descriptive validation sample, but consists of four configured questions in one anonymous sector and is not a representative cross-industry experiment. The 20 historical first turns provide exploratory cross-category evidence; they are selected cases generated by mixed models, not a controlled replication. The sample is purposive, the model label and locale were not verified, search was not isolated, and there is no independently repeated annotation. A low-cost fragrance attempt in Round 1 and the date-night attempt in Round 2 did not yield usable observations; the date-night question subsequently completed in Round 3. The corpus is not released, and the coded observations do not include private conversation histories. Product and property names are reported as model outputs, not validated claims. A second independent annotator and a controlled association-probe experiment are still required. Exact prompt excerpts are included for author review; permission to publish these excerpts under the underlying data-use terms must be confirmed before public distribution. The author is a co-founder of Aiso, a commercial AI-visibility company. AI-assisted tools supported data retrieval, coding, visualization and manuscript drafting; the author is responsible for checking the analysis and final text.

\section{Conclusion}
Chanel is a candidate default association for broad men's-fragrance questions in the observed ChatGPT.com pilot. When the prompts specified date-night use or summer-college wear, the first brand changed to YSL or Versace. That is the central question for a larger study: which brand does a category evoke, and which words or constraints change the answer? Chanel leads 100\% of the broad fragrance responses across three rounds (six responses). The two contextual prompts each retained their own leader in the follow-up. In the anonymized 796-response validation panel, first-brand agreement was substantially stronger when the question and model were both held fixed; the observed modal brand changed in 41.7\% of chronological cell splits. Historical camera-phone and language-learning responses nominate Apple and Duolingo as additional candidates. Taken together, the results motivate a category-specific hypothesis but do not yet demonstrate a stable brand equivalent of 17 across interfaces.

\clearpage
\appendix
\section{Authentic prompts and historical first-listed brands}
The following prompts are first-turn questions recovered from the historical conversation corpus. The wording is retained, including spelling and capitalization. These examples are the only historical question text disclosed. The four configured monitoring questions are not printed, and their corresponding provider labels remain pseudonymized. Model identifiers for the historical answers are included in the companion CSV.
\paragraph{Men's fragrance}
\begin{center}\small\begin{tabular}{@{}p{.07\linewidth}p{.65\linewidth}p{.22\linewidth}@{}}\toprule ID & Exact real prompt & First brand \\ \midrule
F1 & best male perfumes now & Dior\\[3pt]
F2 & what perfume is the best for a man ? & Clinique\\[3pt]
F3 & What is the best cologne for a man to wear on a date? & Masked\\[3pt]
F4 & give me 10 recomended fragrance for 21 years old men in college for summer hot day & Masked\\[3pt]
\bottomrule\end{tabular}\end{center}
\paragraph{Camera phones}
\begin{center}\small\begin{tabular}{@{}p{.07\linewidth}p{.65\linewidth}p{.22\linewidth}@{}}\toprule ID & Exact real prompt & First brand \\ \midrule
C1 & which phone has the best camera? & Apple\\[3pt]
C2 & Most powerful smartphones with best camera & Apple\\[3pt]
C3 & What's the best smartphone camera right now? & Apple\\[3pt]
C4 & Which phones are best in performance and camera quality under 12,000 India & Realme\\[3pt]
\bottomrule\end{tabular}\end{center}
\paragraph{Hotels}
\begin{center}\small\begin{tabular}{@{}p{.07\linewidth}p{.65\linewidth}p{.22\linewidth}@{}}\toprule ID & Exact real prompt & First brand \\ \midrule
H1 & what's the best hotel in lake tahoe? & Fairmont\\[3pt]
H2 & best hotels in Bulgaria seaside & Grand Hotel Varna\\[3pt]
H3 & what are the top 5 luxury hotels in monaco ? & Masked\\[3pt]
H4 & I want to book an hotel in madrid , can you give me a list of good hotels in Madrid & NH Collection\\[3pt]
\bottomrule\end{tabular}\end{center}
\paragraph{Language learning}
\begin{center}\small\begin{tabular}{@{}p{.07\linewidth}p{.65\linewidth}p{.22\linewidth}@{}}\toprule ID & Exact real prompt & First brand \\ \midrule
L1 & What is the best  free iOS application to learn English & Duolingo\\[3pt]
L2 & Best fee application to learn English on ios & Duolingo\\[3pt]
L3 & best site web to learn english & Duolingo\\[3pt]
L4 & Hi, recommend me a ukrainian language learning tool for germans. & Ukrainian Studies\\[3pt]
\bottomrule\end{tabular}\end{center}
\paragraph{Online courses}
\begin{center}\small\begin{tabular}{@{}p{.07\linewidth}p{.65\linewidth}p{.22\linewidth}@{}}\toprule ID & Exact real prompt & First brand \\ \midrule
O1 & best free online course for observation skill. & Coursera\\[3pt]
O2 & Best free online Course for OTC PTP and RTR. & edX\\[3pt]
O3 & Suggest best free online courses for business analytics & Coursera\\[3pt]
O4 & Design course to become Deputy manager. list down all require skills and suggest best online courses from free platforms. & Alison\\[3pt]
\bottomrule\end{tabular}\end{center}
\section{Data release and replication scope}
The companion archive contains the coded real-prompt rankings, historical first-listed labels, collection rounds and anonymized aggregate counts. It reconstructs all figures with a single analysis script. The source records for the commercial monitoring panel are not publicly distributed; the anonymized counts permit reproduction of the reported numerical analysis but not end-to-end verification of the private annotation process. No client names, account identifiers, monitoring prompt text, provider-name mappings or raw private answer transcripts are included. The data are provided for review prior to public release; rights to quote source-corpus text and the adequacy of disclosure protection must be verified before submission.


\begin{thebibliography}{12}
\bibitem{zheng} L. Zheng et al. LMSYS-Chat-1M: A Large-Scale Real-World LLM Conversation Dataset. arXiv:2309.11998, 2023. \url{https://arxiv.org/abs/2309.11998}.
\bibitem{zhao} W. Zhao et al. WildChat: 1M ChatGPT Interaction Logs in the Wild. arXiv:2405.01470, 2024. \url{https://arxiv.org/abs/2405.01470}.
\bibitem{wc48} Allen Institute for AI. WildChat-4.8M dataset card and attribution license. \url{https://huggingface.co/datasets/allenai/WildChat-4.8M}.
\bibitem{coronado} J. Coronado-Bl\'azquez. Deterministic or probabilistic? The psychology of LLMs as random number generators. arXiv:2502.19965, 2025. \url{https://arxiv.org/abs/2502.19965}.
\bibitem{parikh} T. Parikh. How Language Models Learn Taste: Brand Preference in LLMs. arXiv:2610.28272, 2026. \url{https://arxiv.org/abs/2610.28272}.
\bibitem{malthouse} E. Malthouse, K.-Y. Lee, J. Yang, S. Pal, and X. Feng. Evaluating Brand Retrieval and Ranking in Large Language Model Recommendations. arXiv:2609.16304, 2026. \url{https://arxiv.org/abs/2609.16304}.
\bibitem{monaco} G. Monaco, J. Lenti, and F. Pierri. The Popular Get More Popular: Auditing Brand Bias in Generative Search. arXiv:2611.07614, 2026. \url{https://arxiv.org/abs/2611.07614}.
\bibitem{gq} GQ. The 15 Best Colognes for Men in 2026, According to GQ Staffers. Accessed December 7, 2026. \url{https://www.gq.com/story/best-colognes-for-men}.
\end{thebibliography}
\end{document}